\documentclass[]{fairmeta}

\usepackage{amsmath}
\usepackage{amssymb}
\usepackage{tikz}
\usetikzlibrary{arrows.meta,positioning,fit,backgrounds}
\usepackage{pgfplots}
\pgfplotsset{compat=1.17}
\providecommand{\ns}{^{\circ}}

\providecommand{\Description}[2][]{}

\title{LLM2VM: Constrained Distillation of LLM Recommenders into Value Models}

\author[1]{Luoshu Wang}
\author[1]{Yukang Yang}
\author[1]{Yihong Hu}
\author[1]{Qicheng Huang}
\author[1]{Jintao Liu}
\author[1]{Liwei Wang}
\author[1]{Zheng Wu}
\author[1]{Yuting Zhang}
\author[1]{Yang Song}
\author[1]{Chuanqi Wei}
\author[1]{Zellux Wang}
\author[1]{Yaping Zhang}
\author[1]{Penny Pan}
\author[1]{Zhi Li}
\author[1]{Zhihao Zheng}
\author[1]{Olivia Wang}

\affiliation[1]{Meta}

\abstract{
Industrial recommendation systems usually rely on a lightweight \emph{value model} to combine dozens of predictions and signals into a single score that ranks candidates, so every trade-off between competing objectives is made there. In many production systems, 
this model remains a hand-tuned formula, which is re-calibrated through manual analysis and online A/B testing whenever user behavior or upstream predictions drift. Large language models, which learn jointly from user, item, and context signals, produce the holistic ranking judgments that such tuning approximates. Their long chains of thought, however, are too computationally expensive to serve in an industrial ranker, which must respond within a few milliseconds at millions of queries per second.

We present \textsc{LLM2VM}, an end-to-end framework that trains a strong LLM recommender as a teacher and distills it into a lightweight online value model. The teacher is post-trained in two stages: supervised fine-tuning first teaches it to rank each request's candidates listwise, and a second stage further trains it on its own rollouts, either with our proposed \textsc{RankDAgger} method, so that it also learns from states that oracle demonstrations never reach, or with reinforcement learning on a reward computed from user feedback. We further propose \textsc{GuardedDistillation}, a constraint-guided algorithm that fits a lightweight student to the teacher's per-request rankings while keeping guardrail metrics no worse than those of the baseline. The student, which serves in microseconds on CPU, recovers over 90\% of the teacher's ranking gain.

We evaluate \textsc{LLM2VM} on three product surfaces of a large-scale content platform serving billions of users. In seven-day online A/B tests, it increases watch time by 0.96\%, sharing by 1.42\%, and platform sessions by 0.04\% on short-video ranking product surface~A; watch time by 0.93\%, sharing by 3.17\%, and platform sessions by 0.06\% on short-video ranking product surface~B; and platform sessions by 0.02\%, sessions of a high-priority cohort by 0.19\%, and watch time by 0.62\% on feed ranking product surface~C. Several launches have been deployed online and serve live traffic.
}

\correspondence{Luoshu Wang at \email{luoshu@meta.com}}

\begin{document}

\maketitle

\section{Introduction}

Recommender systems are the primary interface between users and content on
modern platforms. Their goal is to show each user content that is engaging and
trustworthy, while preserving platform integrity and
long-term health. This is inherently a multi-objective problem. A production
recommender must balance dozens of competing metrics---watch time, explicit and
implicit feedback, diversity, freshness, creator ecosystem health---and reduce them to one decision, the order in which content is shown.

The dominant industrial paradigm splits this decision in two. One or more large
multi-task networks first predict a score per candidate for each objective; a
lightweight \emph{value model} then combines these predictions and important signals into the single
scalar that determines the final ranking. The two halves are built very differently: whereas the multi-task networks are learned end to end from billions of examples, the value model, where every trade-off is made, is still tuned by hand in many industrial systems. Because traffic is non-stationary, keeping such a formula effective demands continual engineer-driven iteration, and its form is bounded by the hypotheses its tuners choose to test. A learned replacement must nonetheless retain the guardrail metrics and interpretability that make the formula reviewable.

Large language models offer an opportunity to combine prediction scores and important signals in a context-aware way, tailoring each ranking decision to the user and request. They can rank candidates directly from
heterogeneous user, item, and context signals~\citep{bao2023tallrec,hou2024zeroshotrankers,geng2022p5}, forming a holistic, per-request judgment which is close to what a human tuner approximates with weights. They do not,
however, fit the computational serving budget, especially for models that emit long reasoning traces~\citep{wei2022cot}. The first obstacle is serving
compute: an LLM needs an accelerator for every forward pass, whereas a value
model scores large candidate sets on CPU at millions of queries per second, a gap
of several orders of magnitude. The second is latency: decode time grows with the
number of emitted tokens, so a long chain of thought adds hundreds of
milliseconds to a budget of a few. The deliberate reasoning that makes these
models effective is exactly what makes them hard to serve.

We propose \textsc{LLM2VM}, a framework that decouples where ranking judgments are learned from where they are served. An LLM teacher is trained offline to maximize recommendation quality, free of serving constraints; a lightweight but interpretable student value model reproduces its ranking judgments online at microsecond latency on CPU. The computationally light student thus leverages the strong ranking ability of LLMs while meeting the strict latency and throughput budgets of industrial rankers.

To obtain a strong teacher, the \textsc{LLM2VM} framework supports several post-training paradigms. When the objective is complex or reasoning is desired, it supports standard RL-based post-training (e.g., GRPO~\citep{shao2024deepseekmath}). We further introduce \textsc{RankDAgger}, an imitation-learning method in the DAgger family~\citep{ross2011dagger} tailored to ranking. \textsc{RankDAgger} is an efficient, deterministic alternative to RL: it relabels the teacher's own rollouts with a dynamic oracle computed exactly in closed form, so that the teacher also learns from states that oracle demonstrations never reach, and it trains faster with less GPU compute. Both routes yield stronger teachers and, through distillation, stronger students.

We validate \textsc{LLM2VM} on multiple product surfaces of a large-scale content platform, covering short-video and feed ranking. In offline evaluation, the distilled value model recovers more than 90\% of its teacher's gain and outperforms a well-tuned production  baseline. In seven-day online A/B tests, it increases watch time by 0.96\%, sharing by 1.42\%, and platform sessions by 0.04\% on short-video ranking product surface A; watch time by 0.93\%, sharing by 3.17\%, and platform sessions by 0.06\% on short-video ranking product surface B; and platform sessions by 0.02\%, sessions of a high-priority cohort by 0.19\%, and watch time by 0.62\% on feed ranking product surface C.

Our main contributions are as follows:
\begin{itemize}
    \item A training recipe that distills a strong but computationally expensive LLM recommender into an interpretable value model, deployable either as a component of the existing value model or as its replacement.
    \item A flexible post-training strategy for LLM recommenders that supports reasoning-friendly RL (e.g., GRPO) and introduces \textsc{RankDAgger}, an efficient imitation-learning method that trains the teacher on its own rollouts against a dynamic oracle.
    \item A guarded distillation method that transfers the teacher's listwise ranking ability into a lightweight student, here a structurally monotonic one, without regressing guardrail metrics.
    \item Evidence from multiple product surfaces that the improved teacher, combined with distillation, lifts topline metrics with no additional serving compute.
\end{itemize}

\section{Related Work}

\subsection{LLMs for Recommendation}
LLMs have been fine-tuned on user behavior data~\citep{geng2022p5,bao2023tallrec} or prompted to rank candidate lists~\citep{hou2024zeroshotrankers,sun2023rankgpt}. Generative recommenders decode semantic item IDs~\citep{rajput2023recommender} and increasingly replace stages of the industrial cascade~\citep{zhai2024hstu,deng2025onerec}, some reasoning before they recommend~\citep{liu2025onerec}. All of them incur the LLM's decoding compute at serving time. Other work keeps the LLM offline, using it to generate features~\citep{xi2024towards}, label relevance~\citep{thomas2024large}, or teach smaller rankers~\citep{cui2024distillation,liang2025external}. We likewise keep the LLM offline, but distill it into the value model rather than the ranker. How such an LLM ranker is post-trained also matters. Supervised fine-tuning on oracle rankings is behavior cloning and suffers from covariate shift~\citep{ross2011dagger}. Learning-to-search methods label the states the learner actually visits with a reference policy~\citep{daume2009searn,chang2015lols}, dynamic oracles supply this reference for any partial output~\citep{goldberg2012dynamic}, and on-policy distillation carries the idea to LLMs~\citep{agarwal2024policy}. With an oracle, imitation can be exponentially more sample-efficient than policy gradient~\citep{sun2017deeply}; GRPO~\citep{shao2024deepseekmath} instead needs no target ordering and lets the model reason before answering~\citep{shao2024deepseekmath,guo2025deepseek}. Our teacher supports both routes.

\subsection{Constrained Multi-Objective Fusion}
Industrial rankers predict many engagement signals with multi-task networks~\citep{ma2018mmoe,tang2020progressive} and fuse them into a single score, often through a manually tuned formula~\citep{zhao2019recommending}. One line of work automates the tuning of this formula: its weights have been searched by constrained Bayesian optimization over online experiments~\citep{letham2019constrained}, Pareto-efficient search~\citep{lin2019pareto}, or per-session reinforcement learning~\citep{zhang2022multi}, and HyperZero~\citep{cai2025hyperzero} uses hourly online feedback to find a viable set of value-model weights within days rather than the weeks generic auto-tuners need. A second line keeps secondary metrics close to a reference while improving a primary one, from click shaping~\citep{agarwal2011click} to constrained actor-critic for short video~\citep{cai2023two}; proxy-Lagrangian methods extend such constraints to non-differentiable rates~\citep{cotter2019optimization}. Both lines still tune a fixed formula from sparse, delayed online feedback. EMER~\citep{he2025emer} goes further and replaces the formula with a learned ranking model trained on pairwise preferences derived from logged engagements and multi-task predictions. LLM2VM likewise learns the value model itself, but draws dense supervision from an offline LLM teacher rather than from per-objective engagement labels, and enforces the protected-metric constraints during distillation.

\subsection{Distillation into Interpretable Models}
Knowledge distillation~\citep{bucilua2006compression,hinton2015distilling} has been adapted to ranking~\citep{tang2018rankingdistill}, including distilling LLM rankers into small cross-encoders~\citep{sun2023rankgpt}. These students remain neural networks. Ours must score each candidate on its own to run inside the value model, so per-request orderings must be converted into scores that are comparable across requests, and the student should also be interpretable and monotonic. Generalized additive models~\citep{lou2012intelligible,lou2013ga2m} and their neural variants~\citep{agarwal2021neural} have been applied to learning to rank~\citep{zhuang2021interpretable} and to auditing black-box models through distillation~\citep{tan2018distill}, while lattice models enforce monotonicity by construction~\citep{gupta2016monotonic}. Interpretable models are also preferred over post-hoc explanations when a model must be audited~\citep{rudin2019stop}. Our framework accepts any student models that is monotonic, computationally light at serving time and interpretable.

\section{Problem Formulation}
\label{sec:problem}

\begin{figure*}[t]
  \centering
  \includegraphics[width=\textwidth]{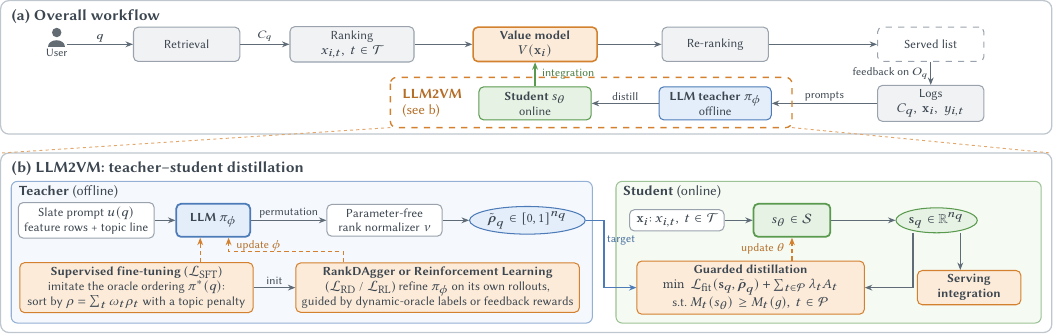}
  \caption{Overview of LLM2VM. (a)~The value model fuses the predicted target scores $x_{i,t}$ of a request $q$ into one ranking score $V(\mathbf{x}_i)$; LLM2VM integrates into it a student distilled from an offline LLM teacher. (b)~The teacher $\pi_\phi$ ranks the slate from the prompt $u(q)$, and the rank normalizer $\nu$ maps its permutation to targets $\tilde{\boldsymbol{\rho}}_q$. $\pi_\phi$ is fine-tuned on the oracle ordering $\pi^*$ ($\mathcal{L}_{\mathrm{SFT}}$) and then trained on its own rollouts, either by RankDAgger against the dynamic oracle $a^*$ ($\mathcal{L}_{\mathrm{RD}}$) or by reinforcement learning on a reward from user feedback ($\mathcal{L}_{\mathrm{RL}}$). The student $s_\theta\in\mathcal{S}$ is trained on $\tilde{\boldsymbol{\rho}}_q$ under guards on the protected targets $\mathcal{P}$ and integrated into serving.}
  \Description{Two-row diagram. The top row shows the funnel of retrieval, ranking, value model and re-ranking; an LLM2VM box below it, containing an offline LLM teacher distilled into an online student, feeds the value model, and logs of served lists feed prompts to the teacher. The bottom row expands the LLM2VM box: the teacher reads a slate prompt, is trained by supervised fine-tuning and then post-trained by RankDAgger or reinforcement learning, and its permutation is mapped to per-candidate targets by a rank normalizer; the student model is fit to these targets by guarded distillation and integrated into serving.}
  \label{fig:overview}
\end{figure*}

\subsection{Setup}
\label{sec:setup}

We study the stage after ranking that fuses each candidate's predicted scores (Figure~\ref{fig:overview}a). A request $q$ comes with a candidate set $C_q$ of $n_q=|C_q|$ items, each described by a feature vector $\mathbf{x}_i\in\mathbb{R}^F$. Beyond engagement predictions $x_{i,t}$  for each online target $t\in\mathcal{T}$ (e.g., positive like/share or negative skip/not-interested), $\mathbf{x}_i$ also incorporates quality and other upstream signals consumed by the value model. A value model $V:\mathbb{R}^F\to\mathbb{R}$ combines these scores into one, and $C_q$ is served in decreasing order of $V(\mathbf{x}_i)$; $V_{\mathrm{base}}$ denotes the baseline value model.

\paragraph{Oracle relevance}
A served slate $C_q$ contains viewed candidates $O_q\subseteq C_q$, on which user feedback $y_{i,t}$ is observed, and \emph{unseen} candidates $C_q\setminus O_q$, which were served but never viewed and therefore carry no feedback. The oracle relevance maps each target through a nonnegative rule $\psi_t$, applied to the observed feedback $y_{i,t}$ for viewed candidates and to the upstream prediction $x_{i,t}$ for unseen ones, and combines the results with signed weights $\omega_t$ ($\omega_t<0$ for negative targets):
\begin{equation}
\rho(q,i)=\sum_{t\in\mathcal{T}}\omega_t\,\rho_t(q,i),\qquad
\rho_t(q,i)=
\begin{cases}
\psi_t(y_{i,t}), & i\in O_q,\\
\psi_t(x_{i,t}), & i\in C_q\setminus O_q.
\end{cases}
\label{eq:oracle}
\end{equation}
Labels built from feedback alone would discard the unseen candidates; the predicted branch keeps them, so $\rho$ covers the whole slate and every served candidate contributes to training. The oracle ordering $\pi^*(q)$ sorts $C_q$ by $\rho$ with a topic-repetition penalty and supervises the teacher (Section~\ref{sec:recdag}).

\paragraph{Evaluation}
Offline, ranking quality is measured per target on viewed candidates by per-request NDCG@10~\citep{jarvelin2002ndcg} with gain $\rho_t$; $M_t(V)$ is its request-weighted average for a scorer $V$ (Section~\ref{sec:exp-setup}). For a negative target the gain is flipped, so a higher $M_t$ is always better. We also evaluate ranking quality in online A/B experiments.

\subsection{Value-Model Distillation}
\label{sec:distill-problem}

LLM2VM obtains the fused score from a teacher and a student (Figure~\ref{fig:overview}b). The teacher $\pi_\phi$ reads the slate through a prompt $u(q)$ and outputs an ordering of $C_q$ (Section~\ref{sec:recdag}); a parameter-free, order-preserving rank normalizer $\nu$ maps it to targets $\tilde{\boldsymbol{\rho}}_q=(\tilde\rho_i)_{i\in C_q}\in[0,1]^{n_q}$ (Section~\ref{sec:signal}). The student scores each candidate from $\mathbf{x}_i$ alone, $\mathbf{s}_q=(s_\theta(\mathbf{x}_i))_{i\in C_q}$ with $s_\theta\in\mathcal{S}$ (Section~\ref{sec:student}). Distillation fits $\mathbf{s}_q$ to $\tilde{\boldsymbol{\rho}}_q$ while keeping every protected target $t\in\mathcal{P}\subseteq\mathcal{T}$ no worse than a reference scorer $g$:
\begin{equation}
\min_{s_\theta\in\mathcal{S}}\;\mathbb{E}_q\big[\mathcal{L}_{\mathrm{fit}}(\mathbf{s}_q,\tilde{\boldsymbol{\rho}}_q)\big]
\quad\text{s.t.}\quad M_t(s_\theta)\ge M_t(g)\quad\forall\,t\in\mathcal{P}.
\label{eq:problem}
\end{equation}

\section{The LLM2VM Framework}

Figure~\ref{fig:overview}b summarizes the pipeline: construct LLM-powered oracular data, train a LLM Native Recommender on its own rollouts (Section~\ref{sec:recdag}), normalize LLM recommender output (Section~\ref{sec:signal}), and the student is fit to them under guards (Sections~\ref{sec:student}--\ref{sec:guard}) before entering serving (Section~\ref{sec:integration}).

\subsection{Training the LLM Teacher}
\label{sec:recdag}

The teacher is an LLM-native listwise recommender which generates a complete best-first permutation of the slate, the form both post-training routes below operate on. Concretely, the teacher ranks by generating text: the prompt $u(q)$ describes the whole slate with each candidate indexed by an integer, and the model generates these indices from best to worst. Each emitted index is conditioned on the earlier ones, so the model can express redundancy and topical repetition that a pointwise scorer cannot. Section~\ref{sec:signal} shows other output formats like top-k lists and per-candidate grades

\paragraph{Data and prompt} The data are request-level ranking logs, split by day so that evaluation always follows training. Some labels are rare; share, for instance, occurs on only a small fraction of candidates. To give the model enough examples of each, we add slices of requests enriched for a rare labels and mix them with general traffic in fixed proportions.

Because the teacher runs only offline, the prompt is designed for maximize ranking quality rather than to minimize serving compute. It contains a system instruction with the product objectives, their priority and the output format; the viewer's recent interaction history; a description of each candidate; and every upstream signal with its meaning, polarity and values on the slate (Appendix~\ref{app:prompt}). The signals are organized per feature rather than per candidate: each signal is presented as the ordering it induces over the slate, along with its underlying values. The model thus reads each signal's ranking and the margins within it directly, and its task becomes reconciling many partial and possibly conflicting rankings with the user's context, rather than comparing raw numbers across rows. Content-topic groupings make redundancy within the slate explicit. The completion is an optional free-text rationale followed by exactly one \texttt{\#ranking} line that lists every candidate index once, best first (Appendix~\ref{app:prompt}). Only this line is parsed. An output is \emph{invalid} if the line is missing or is not a permutation of $C_q$, i.e., it omits or repeats a candidate or names an index outside the slate.

\paragraph{Oracle}
\label{par:oracle}
For each served slate, the oracle accounts for both real user feedback on the viewed candidates and the unviewed ones. Covering unviewed candidates matters for the teacher's later rollouts, which often place them at positions never observed in the logs; it improves generalization and raises the headroom of the teacher. We instantiate Eq.~\eqref{eq:oracle} as follows:

\begin{itemize}
\item Each viewed candidate $i\in O_q$ is assigned to a behavior band $B(i)\in\{1,\dots,n_B\}$ determined by its strongest observed feedback. Bands are ordered by the strength of that feedback: strong explicit engagement first, then passive consumption, and finally negative signals such as skips and explicit negative feedback. Let $\rho^{\mathrm{pred}}(q,i)=\sum_{t}\omega_t\,\psi_t(x_{i,t})$ be the predicted branch of Eq.~\eqref{eq:oracle}, a signed combination of the upstream ranker's head predictions that credits predicted good outcomes and debits predicted negative feedback. Then
\begin{equation}
\rho(q,i)=
\begin{cases}
\beta_{B(i)}+\rho^{\mathrm{pred}}(q,i), & i\in O_q,\\
\rho^{\mathrm{pred}}(q,i), & i\in C_q\setminus O_q,
\end{cases}
\label{eq:bands}
\end{equation}
with band offsets $\beta_1>\beta_2>\dots>\beta_{n_B}$. Consecutive offsets differ by more than the range of $\rho^{\mathrm{pred}}$, so the bands never overlap, and within a band candidates are ordered by $\rho^{\mathrm{pred}}$. The offset of the passive-consumption band is zero, which places unviewed candidates on the same scale as passively consumed ones.
\item The resulting order is two-level: observed feedback determines the band, and $\rho^{\mathrm{pred}}$ orders candidates within it. For unviewed samples, the oracle does not treat them as negatives but ranks them by their predicted relevance, so a promising unviewed candidate can stand out. Training on these served but unviewed candidates also reduces exposure and popularity bias~\citep{joachims2017unbiased}.
\item The ordering is built one slot at a time, penalizing topics already placed:
\begin{equation}
a^*(q \mid P) = \operatorname*{arg\,max}_{i\in C_q\setminus P}
\bigl[\rho(q,i) - \lambda\, n_{\mathrm{topic}(i)}(P)\bigr],
\label{eq:oracle-step}
\end{equation}
where $P$ is the prefix placed so far and $n_{c}(P)$ counts earlier placements of topic $c$; a quota repair then guarantees $k$ distinct topics among the top $d$. We write $\pi^*(q\mid P)$ for the ordering built by repeating Eq.~\eqref{eq:oracle-step} from prefix $P$, and $\pi^*(q)=(\pi^*_1,\dots,\pi^*_{n_q})$ for the one built from the empty prefix.
\end{itemize}

\paragraph{Stage 1: SFT}
Stage~1 trains the model to emit the oracle ordering from $u(q)$ with next-token cross-entropy,
\begin{equation}
\mathcal{L}_{\mathrm{SFT}}(\phi) = -\frac{1}{n_q}\sum_{r=1}^{n_q}
\log \pi_\phi\bigl(\tau(\pi^*_r) \mid u(q),\, \tau(\pi^*_{<r})\bigr),
\label{eq:sft}
\end{equation}
where $\tau(i)$ is the token sequence of index $i$ (the log-probability of a multi-token index is the sum over its tokens). SFT teaches the output format and most of the ranking policy, but every prefix it trains on is an oracle prefix $\pi^*_{<r}$. At inference the model conditions on its own earlier placements instead. Once it misplaces a candidate, every later step sees a prefix that never occurred in training; this mismatch between training and inference states is the covariate shift of behavior cloning~\citep{ross2011dagger}. In listwise ranking the damage compounds: one early mistake degrades the ordering of everything after it and, with a topic-aware target, changes which topics the rest of the list still owes.

\begin{figure}[t]
\centering
\includegraphics[width=0.6\linewidth]{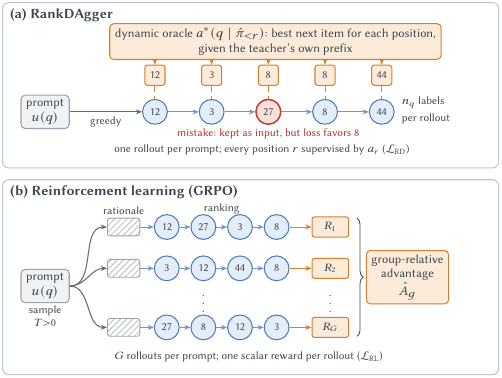}
\caption{Stage-2 training signals. (a) RankDAgger feeds the teacher's greedy rollout back as input and labels every position with the dynamic oracle's best next item given the teacher's own prefix; a mistake (red) stays in the input, but the cross-entropy at that position favors the oracle's item, and later positions still condition on the teacher's choice. (b) GRPO samples $G$ rollouts, optionally preceded by a rationale, and scores each with one scalar reward, normalized within the group.}
\Description{Two panels. Top: a prompt feeds one greedy rollout of five candidate circles; an orange dynamic-oracle bar gives, for each position, the best next item given the teacher's own prefix; the third circle, a mistake, is highlighted in red, kept as input, and labeled with the oracle's item. Bottom: a prompt fans out to G sampled rollouts, each starting with a hatched rationale block followed by candidate circles and ending in one reward box; a brace collects the rewards into a group-relative advantage.}
\label{fig:rd-vs-grpo}
\end{figure}

\paragraph{Stage 2: post-training on the teacher's own rollouts}
Stage~2 removes this mismatch by training the teacher on orderings it generates itself. Starting from the Stage~1 checkpoint, the teacher ranks training requests, and these rollouts are used to update $\phi$. We support two ways to turn a rollout into a training signal (Figure~\ref{fig:rd-vs-grpo}). RankDAgger (Route~1) supervises every position of the rollout with the dynamic oracle's best next choice ($\mathcal{L}_{\mathrm{RD}}$, Eq.~\eqref{eq:rankdagger}). Reinforcement learning (Route~2) scores the whole ordering with a reward computed from user feedback ($\mathcal{L}_{\mathrm{RL}}$, Eq.~\eqref{eq:grpo}).

\paragraph{Route 1: RankDAgger}
Because the oracle builds its ordering one slot at a time, running Eq.~\eqref{eq:oracle-step} from any prefix gives the best continuation of that prefix in closed form, i.e., a dynamic oracle~\citep{goldberg2012dynamic}. A label is therefore available for every state the teacher can reach, including states in which it has placed unseen candidates differently from the log, and RankDAgger supervises these states directly. For each training request, RankDAgger
\begin{itemize}
\item decodes the current teacher greedily, exactly as served, giving its own ordering $\hat\pi=(\hat\pi_1,\dots,\hat\pi_{n_q})$, where $\hat\pi_r$ is the candidate it places at position $r$;
\item labels every position $r$ with the dynamic oracle's choice $a_r=a^*(q\mid \hat\pi_{<r})$, the best candidate to place next given the teacher's own first $r-1$ placements;
\item takes one step on the dense cross-entropy
\begin{equation}
\mathcal{L}_{\mathrm{RD}}(\phi) = -\frac{1}{n_q}\sum_{r=1}^{n_q}
\log \pi_\phi\bigl(\tau(a_r) \mid u(q),\, \tau(\hat\pi_{<r})\bigr).
\label{eq:rankdagger}
\end{equation}
\end{itemize}
Eqs.~\eqref{eq:sft} and~\eqref{eq:rankdagger} differ only in the prefix: SFT conditions on the oracle's prefix $\pi^*_{<r}$, whereas RankDAgger conditions on the teacher's own prefix $\hat\pi_{<r}$, mistakes included, and labels each position with the oracle's best next candidate given that prefix. The rollout comes entirely from the teacher and is never edited. If the teacher's choice at position $r$ differs from $a_r$, it remains in the input for later positions, while the loss shifts probability toward $a_r$; otherwise, the loss raises the probability of the teacher's own choice. RankDAgger thus supervises exactly the states the served model reaches, including those after a mistake, which SFT never visits. Because each candidate index is a single token, all $n_q$ labels fit in one sequence, so a step takes as much compute as one SFT example.

\paragraph{Relation to DAgger}
Like DAgger~\citep{ross2011dagger}, RankDAgger labels the current policy's rollouts with an expert and maximizes the likelihood of the expert's actions, with no reward. It differs from DAgger in two ways. It does not aggregate data across iterations, so every training state comes from the policy being updated. And because our expert is a closed-form rule, it is queried at every position of every rollout, rather than once per rollout after a frozen learner prefix as in single-cut variants~\citep{chang2015lols}; SFT plays the role of DAgger's expert-only first iteration.

\paragraph{Route 2: Reinforcement learning with GRPO}
For each prompt, GRPO~\citep{shao2024deepseekmath} samples $G$ completions $o_g$ at temperature $>0$, parses each into a permutation $P_g$, and scores it with
\begin{equation}
\begin{aligned}
R(o_g) = {}& \sum\nolimits_{t} w_t\, \mathrm{NDCG}@k\bigl(P_g;\rho_t(q,\cdot)\bigr)\\
&+ w_{\mathrm{div}} D(P_g) - w_{\mathrm{fmt}}\, \mathbb{I}[o_g\ \text{invalid}],
\end{aligned}
\label{eq:grpo-reward}
\end{equation}
where $D$ is an optional head-of-list diversity term and $\mathbb{I}[\cdot]$ the indicator of an invalid output as defined above. With group-relative advantages $\hat A_g=(R(o_g)-\bar R)/\mathrm{std}(R)$, the policy minimizes a clipped surrogate with a KL penalty to the SFT model $\pi_{\mathrm{SFT}}$,
\begin{equation}
\begin{aligned}
\mathcal{L}_{\mathrm{RL}}(\phi) = {}& -\frac{1}{G}\sum_{g=1}^{G}\frac{1}{|o_g|}\sum_{j=1}^{|o_g|}
\min\bigl(\xi_{g,j}\hat A_g,\ \mathrm{clip}(\xi_{g,j},1\!-\!\epsilon,1\!+\!\epsilon)\,\hat A_g\bigr)\\
&+c_{\mathrm{KL}}\,\mathrm{KL}\bigl(\pi_\phi\,\|\,\pi_{\mathrm{SFT}}\bigr),
\end{aligned}
\label{eq:grpo}
\end{equation}
where $\xi_{g,j}$ is the ratio of the probabilities that $\pi_\phi$ and the sampling policy assign to the $j$-th token of $o_g$. GRPO offers two properties that no imitation method shares. \emph{It needs no target ranking:} the reward is computed directly from observed user behavior, so the objective can be any function of the served list, including non-decomposable list-level metrics, and requires no hand-designed $\rho$; the teacher can thus discover orderings the rule would never prefer. \emph{It supports reasoning:} because only the final permutation is scored, the completion may begin with a free-text rationale, weighing conflicting signals or relating candidates to the viewer's history, which is credited only through the ranking it leads to. RankDAgger remains the default whenever an oracle can be written down, at the risk of inheriting the rule's errors (Section~\ref{sec:exp-teacher}). LLM2VM distills only the final ordering, so the choice is invisible downstream.

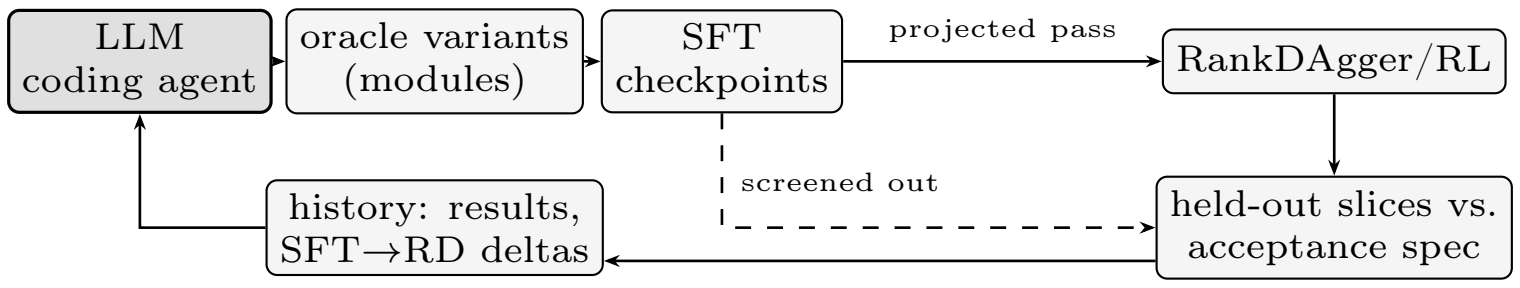
\begin{figure}[t]
\centering
\begin{tikzpicture}[
  font=\scriptsize, >={Stealth[length=3pt]},
  bx/.style={draw, rounded corners=2pt, align=center, inner sep=2.5pt, fill=black!4},
  ag/.style={bx, fill=black!12, line width=0.6pt},
  fl/.style={->, line width=0.5pt}]
\node[ag] (agent) at (0,0) {LLM\\coding agent};
\node[bx] (var) at (1.95,0) {oracle variants\\(modules)};
\node[bx] (sft) at (3.85,0) {SFT\\checkpoints};
\node[bx] (rd) at (7.9,0) {RankDAgger/RL};
\node[bx] (eval) at (7.9,-1.1) {held-out slices vs.\\acceptance spec};
\node[bx] (hist) at (1.95,-1.1) {history: results,\\SFT$\to$RD deltas};
\draw[fl] (agent) -- (var);
\draw[fl] (var) -- (sft);
\draw[fl] (sft) -- node[above, font=\tiny]{projected pass} (rd);
\draw[fl] (rd) -- (eval);
\draw[fl, dashed] (sft.south) |- node[pos=0.3, right, font=\tiny]{screened out} (eval.west);
\draw[fl] (eval.west |- 0,-1.32) -- (hist.east |- 0,-1.32);
\draw[fl] (hist) -| (agent);
\end{tikzpicture}
\caption{Agentic oracle tuning: variants are trained by SFT, screened from SFT$\to$RankDAgger deltas, evaluated, and fed back to the agent.}
\Description{A loop diagram: an LLM coding agent proposes oracle variants, which are trained by SFT; variants projected to pass continue to RankDAgger, the rest are screened out; all are evaluated on held-out slices against the acceptance specification, and the results and SFT-to-RankDAgger deltas feed back into the agent's history.}
\label{fig:agent}
\vspace{-10pt}
\end{figure}

\paragraph{Agentic oracle tuning}
The oracle has many free parameters, from the band offsets to the topic quotas. They cannot be tuned on the oracle ordering alone, because Stage~2 moves the policy away from its SFT initialization, and tuning them by hand would take one engineer-driven SFT-plus-RankDAgger run per idea. We therefore let an LLM coding agent tune the oracle in a closed loop (Figure~\ref{fig:agent}): it proposes a batch of variants, trains them in parallel, and screens out after SFT those projected to fail, so that only promising variants reach Stage~2 (Appendix~\ref{app:teacher}).

\subsection{Rank Normalizer}
\label{sec:signal}

The rank normalizer $\nu$ turns any of the teacher's output forms (Section~\ref{sec:recdag}) into one target per candidate in $[0,1]$. Let $\mathrm{rank}_q(i)\in\{1,\dots,n_q\}$ be the teacher's position for candidate $i$, and candidates left tied by the output, such as those missing from a top-$k$ list, share their average position. Let $\mathrm{pct}_q$ be the within-request percentile and $\mathrm{pct}$ the global one. We propose three forms:
\begin{flalign}
&\text{(a) ordering:}\quad \tilde\rho_i=\frac{n_q-\mathrm{rank}_q(i)}{n_q-1}, && \label{eq:nu-pct}\\
&\text{(b) grades:}\quad \tilde\rho_i=\mathrm{pct}\bigl(2b_i+\mathrm{pct}_q(V_{\mathrm{base}}(\mathbf{x}_i))\bigr), && \label{eq:nu-grade}\\
&\text{(c) blended:}\quad \tilde\rho_i=\lambda\,\tilde\rho_i^{\mathrm{LLM}}+(1-\lambda)\,\tilde\rho_i^{\mathrm{aux}}. && \label{eq:nu-blend}
\end{flalign}
Form (a) covers a complete permutation or a top-$k$ list: the first candidate gets $1$ and the last $0$. It is faithful because both the LLM's judgment and NDCG are defined per request. Form (b) covers a grade $b_i\in\{0,1,\dots\}$ per candidate; the baseline's score breaks ties within a grade, and the factor $2$ keeps grades apart because $\mathrm{pct}_q\in[0,1]$. Form (c) mixes the LLM target $\tilde\rho_i^{\mathrm{LLM}}$ from (a) or (b) with a conventional label $\tilde\rho_i^{\mathrm{aux}}\in[0,1]$ for the same candidate, such as a logged engagement outcome, so that $\lambda\in[0,1]$ controls how far the student follows the teacher rather than the logged outcome.

\subsection{Student and Distillation Objectives}
\label{sec:student}
\label{sec:objectives}

The student $s_\theta\in\mathcal{S}$ scores each candidate from $\mathbf{x}_i$ alone, so it can run inside the value model, and is trained by gradient descent on the losses below and the guards of Section~\ref{sec:guard}. Beyond these two requirements the framework places no restriction on $\mathcal{S}$: the teacher, the rank normalizer, the losses and the guards never inspect the student's form. To serve as a value model, the student should additionally have three properties:
\begin{itemize}
\item \emph{Monotonicity.} The score is monotone in each input along its prior direction, non-decreasing in a positive target such as predicted share and non-increasing in a negative one such as predicted skip, so a review claim such as ``a higher predicted share never lowers the score'' holds by construction rather than only on a test set.
\item \emph{Low serving compute.} The score is computed on CPU in microseconds per candidate, without accelerators or large matrix multiplications.
\item \emph{Interpretability.} The contribution of each input to the score can be inspected and reviewed directly.
\end{itemize}
Any class with these properties qualifies, for example the incumbent formula family (Method~1 in Section~\ref{sec:integration}) or monotone additive models; a small neural network trades interpretability and serving compute for expressiveness. The student in our experiments satisfies all three properties by construction; Appendix~\ref{app:student-gam} gives its form.

The distillation objective $\mathcal{L}_{\mathrm{fit}}$ combines three terms:
\begin{equation}
\mathcal{L}_{\mathrm{fit}} = \mathcal{L}_{\mathrm{list}}
+ \lambda_{\mathrm{point}} \mathcal{L}_{\mathrm{point}}
+ \lambda_{\mathrm{reg}} \mathcal{R}(\theta).
\label{eq:fit}
\end{equation}
The pointwise term is soft-label binary cross-entropy between the student score $s_i=s_\theta(\mathbf{x}_i)$, scaled by temperature $T$, and the teacher target,
\begin{equation*}
\mathcal{L}_{\mathrm{point}} = -\frac{1}{N}\sum\nolimits_i \big[\tilde\rho_i \log\sigma(s_i/T) + (1-\tilde\rho_i)\log\big(1-\sigma(s_i/T)\big)\big].
\end{equation*}
The listwise term is computed within each request, since serving only orders a request's candidates. We support four learning-to-rank losses (Appendix~\ref{app:student-gam}); RankNet, for example, uses the teacher's margin as a soft pairwise target~\citep{burges2005ranknet},
\begin{equation*}
\mathcal{L}_{\mathrm{list}} = \operatorname*{mean}_{q,\; i,j\in C_q} \mathrm{BCE}\Big(\sigma(s_i-s_j),\ \sigma\big((\tilde\rho_i-\tilde\rho_j)/T_{\mathrm{p}}\big)\Big).
\end{equation*}
Since $\mathcal{L}_{\mathrm{list}}$ depends only on score differences and cannot fix the score offset, it is always paired with a small pointwise weight. The regularizer $\mathcal{R}$ keeps the learned curves smooth (Appendix~\ref{app:student-gam}).

\subsection{Guarded Distillation Algorithm}
\label{sec:guard}

\begin{figure}[t]
\centering
\begin{tikzpicture}
\begin{axis}[
  name=gate, width=0.32\linewidth, height=33mm,
  xlabel={gap $M_t(g)-M_t(s_\theta)$}, ylabel={updated $\lambda_t$},
  xlabel style={font=\scriptsize}, ylabel style={font=\scriptsize},
  tick label style={font=\scriptsize},
  xmin=-1, xmax=1, ymin=0.45, ymax=1.9,
  xtick={0}, ytick={0.7,1,1.6},
  yticklabels={$\eta^{-}\lambda_t$,$\lambda_t$,$\eta^{+}\lambda_t$},
  grid=major, grid style={black!12},
  title={\scriptsize (a) one update}, title style={yshift=-1.5ex}
]
\addplot[densely dotted, black!55] coordinates {(-1,1) (1,1)};
\addplot[very thick, black, const plot] coordinates {(-1,0.7) (0,1.6) (1,1.6)};
\node[font=\tiny, anchor=north] at (axis cs:-0.5,0.68) {satisfied};
\node[font=\tiny, anchor=north] at (axis cs:0.5,1.58) {violated};
\end{axis}
\begin{axis}[
  at={(gate.east)}, anchor=west, xshift=9mm,
  width=0.32\linewidth, height=33mm, ymode=log,
  xlabel={training progress $\rightarrow$},
  xlabel style={font=\scriptsize}, ylabel style={font=\scriptsize},
  tick label style={font=\scriptsize},
  xmin=0, xmax=20, ymin=0.8, ymax=30,
  ytick={1,16.777}, yticklabels={$\lambda_{\min}$,$\lambda_{\max}$},
  xtick=\empty, grid=major, grid style={black!12},
  title={\scriptsize (b) during training}, title style={yshift=-1.5ex}
]
\addplot[thick, black!45, dashed] coordinates {(0,1.000) (1,1.600) (2,2.560) (3,4.096) (4,6.554) (5,10.486) (6,16.777) (7,16.777) (8,16.777) (9,16.777) (10,16.777) (11,16.777) (12,16.777) (13,16.777) (14,16.777) (15,16.777) (16,16.777) (17,16.777) (18,16.777) (19,16.777) (20,16.777)};
\addplot[thick, black] coordinates {(0,1.000) (1,1.600) (2,2.560) (3,4.096) (4,6.554) (5,5.898) (6,5.308) (7,4.778) (8,7.644) (9,6.880) (10,6.192) (11,5.573) (12,5.015) (13,4.514) (14,7.222) (15,6.500) (16,5.850) (17,5.265) (18,4.738) (19,7.581) (20,6.823)};
\end{axis}
\end{tikzpicture}
\caption{Adaptive guard weights via multiplicative dual ascent (Eq.~\eqref{eq:dual}). (a) $\lambda_t$ is multiplied by $\eta^{+}>1$ if guard $t$ is violated ($M_t(g)-M_t(s_\theta)>0$) and by $\eta^{-}<1$ otherwise. (b) $\lambda_t$ during training. Solid: the weight rises while the guard is violated and falls once it holds. Dashed: a guard the student cannot satisfy at any weight; its weight rises to $\lambda_{\max}$ and stays there.}
\Description{Two small plots. The left plot is a step function of the constraint gap: the updated multiplier is eta minus times lambda when the constraint is satisfied and eta plus times lambda when it is violated. The right plot shows two multiplier trajectories on a log scale: a solid one that rises from lambda min and then alternately falls and rises as the guard holds or is violated, and a dashed one that rises to lambda max and stays there.}
\label{fig:dual}
\end{figure}
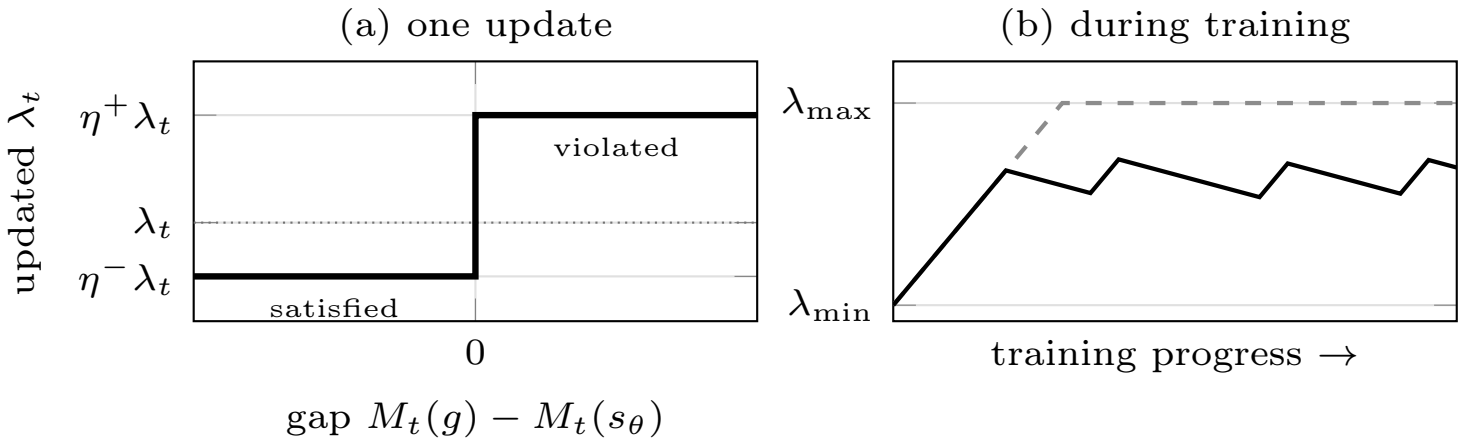

A ranking objective maximizes overall ordering quality and may trade a sparse metric for a dense one, we therefore propose guarded distillation algorithm to enforce the constraints of Eq.~\eqref{eq:problem}. The guardrail target $t$ requires constraint $M_t(s_\theta)\ge M_t(g)$, where the student $s_\theta$ being trained must order target $t$ at least as well as a fixed reference scorer $g$, by default the baseline value model $V_{\mathrm{base}}$. Because $M_t$ is a listwise metric such as NDCG and is not differentiable, we turn it into a pairwise penalty:
\begin{equation}
A_t(s) = \operatorname*{mean}_{\substack{q,\;i,j\in C_q \\ \rho_t(q,i)>\rho_t(q,j)}}
\mathrm{softplus}\big(-(s_i-s_j)\big),
\label{eq:guardloss}
\end{equation}
and the student minimizes
\begin{equation}
\mathcal{L}_{\mathrm{tot}} = \mathcal{L}_{\mathrm{fit}} + \sum\nolimits_{t\in\mathcal{P}} \lambda_t A_t(s),
\label{eq:lagrangian}
\end{equation}
where $\lambda_t$ is the weight of penalty for guard $t$. A fixed weight is a poor choice: the penalty matters only while the constraint is violated, and once the constraint holds, a weight large enough keeps pulling the student away from the teacher target and degrades the ranking performance. We therefore adjust the $\lambda_t$ adaptively every $n_{\mathrm{dual}}$ steps during training:
\begin{equation}
\lambda_t \leftarrow
\begin{cases}
\min(\eta^{+}\lambda_t,\ \lambda_{\max}), & M_t(s_\theta) < M_t(g),\\
\max(\eta^{-}\lambda_t,\ \lambda_{\min}), & \text{otherwise}.
\end{cases}
\label{eq:dual}
\end{equation}
A weight thus rises while its constraint is violated and falls once the constraint holds, so it stays only as large as the guard requires; a constraint the student cannot satisfy at any weight keeps its weight at $\lambda_{\max}$ (Figure~\ref{fig:dual}).
The penalty weight $\lambda_t$ is initialized at $\lambda_{\min}>0$.

\subsection{Integration into Serving}
\label{sec:integration}

The student can be served online through four routes that differ in how much of the incumbent value model they change. Which route fits depends on the team and use case (details in Appendix~\ref{app:integration}).
\begin{itemize}
\item \emph{Method 1, retune the incumbent formula} with teacher distillation: no new component, but capped by the incumbent formula's expressiveness;
\item \emph{Method 2, add the student as a component}: keeps the incumbent's levers and allows gradual rollout;
\item \emph{Method 3, replace the incumbent value model}: one clean score, but the student must carry every business constraint;
\item \emph{Method 4, supply the student's ordering} to the list reranker: no change to the score, but limited by the reranker's arbitration.
\end{itemize}

\section{Experiments}
\label{sec:experiments}

We first verify offline that the LLM teacher ranks better than the baseline and measure how much of its gain survives distillation (Section~\ref{sec:exp-offline}), then evaluate the student on live traffic (Section~\ref{sec:exp-online}).

\subsection{Experimental Setup}
\label{sec:exp-setup}

\paragraph{Data}
Every surface is handled separately: its teacher and student are trained only on that surface's own request logs, and nothing is shared across surfaces. We evaluate on three surfaces of a large-scale content platform serving billions of users, covering both short video ranking and feed ranking scenarios. \emph{Short-video ranking} includes Surface~A and Surface~B, which takes the majority of the short video consumption across the platform; \emph{feed ranking} covers Surface~C, the platform's news feed, which mixes posts of all formats. Offline experiments use the data from Surface~B, with a few dozen candidates per request. Its logs are split by day, so every evaluation set is later than the training data. The training set mixes cohorts selected for sparse outcomes with general traffic in fixed proportions (Section~\ref{sec:recdag}). We evaluate on held-out days: an \emph{action} set of requests in which at least one candidate drew a deliberate action (Table~\ref{tab:posttrain}), and a random sample of general traffic (Table~\ref{tab:distill}). Generalization is tested on a third, counterfactual set (Table~\ref{tab:shift}). For the news feed, the teacher and student are trained the same way on its own logs.

\paragraph{Models}
On each surface, the baseline is the surface's existing value model, which has been optimized over several years. We use two post-trained teachers, both run offline on GPUs: teacher-pro (5.5B parameters) in the post-training study (Table~\ref{tab:posttrain}) and teacher-light (290M) in the distillation study (Table~\ref{tab:distill}). The student is the monotone additive model of Appendix~\ref{app:student-gam}; it runs on CPU and needs orders of magnitude less inference compute than teacher-light.

\paragraph{Offline metrics}
We report per-request NDCG@10 (Section~\ref{sec:problem}) and across-requests AUC weighted by sample and propensity. NDCG measures the within-request ordering that serving needs; AUC checks whether scores are comparable across requests but penalizes a model that only outputs ranks. Both use user feedback logged online on viewed candidates, reweighted by request and propensity, and track online outcomes closely enough to screen candidates offline, shortening iteration from weeks to days.

\paragraph{Online experiments}
We run online A/B tests on all three product surfaces, each arm with about 1\% of traffic for at least seven days, against the surface's baseline value model. We report topline metrics, engagement, and user preference.

\subsection{Offline Results}
\label{sec:exp-offline}

\paragraph{What the LLM teacher does better, and where it falls short}
\label{sec:exp-teacher}

\begin{table}[!htb]
\centering
\caption{Zero-shot and post-training methods versus the baseline value model on the action test set (100k requests), per-request NDCG@10. RankDAgger and GRPO start from the same SFT checkpoint. 
}
\label{tab:posttrain}
\small
\setlength{\tabcolsep}{4pt}
\begin{tabular}{@{}lcccc@{}}
\toprule
Metric & Baseline & Zero-shot & \shortstack{SFT +\\RankDAgger} & \shortstack{SFT +\\GRPO} \\
\midrule
Completion & 0.7090 & 0.5837 & \textbf{0.7311} & 0.7285 \\
Long view  & 0.7559 & 0.6578 & 0.7653 & \textbf{0.7723} \\
Like & 0.6928 & 0.6523 & \textbf{0.6940} & 0.6928 \\
Follow & 0.6165 & 0.6021 & 0.6197 & \textbf{0.6214} \\ 
Share & 0.6229 & 0.6029 & \textbf{0.6786} & 0.6674 \\

\bottomrule
\end{tabular}
\end{table}

Post-training is what makes the LLM a useful teacher (Table~\ref{tab:posttrain}). Zero-shot, teacher-pro trails the baseline on four of the six labels, and on the global test set it emits a valid output (a \texttt{\#ranking} line that is a permutation of $C_q$, Section~\ref{sec:recdag}) for only 83.6\% of requests, against 99.7\% after post training. After post-training, both routes beat the baseline on majority of key labels: RankDAgger by 8.9\% on share and 3.1\% on completion, GRPO by 2.2\% on long view and 0.8\% on follow feedback.

\paragraph{RankDAgger versus GRPO}
GRPO optimizes the ranking metric directly, while RankDAgger imitates the dynamic oracle. Because the optimal next candidate is known here rather than discovered, imitation needs less computation and tuning on four counts: one rollout per prompt instead of $G$, so it sees $G$ times as many distinct requests for the same number of sampled completions; greedy decoding at temperature $0$, identical to serving and reproducible, instead of sampling at temperature $>0$; no KL coefficient, clip ratio or group size to tune; and dense per-position supervision instead of one scalar reward from which the policy must explore its way through $n_q!$ permutations. The two routes reach comparable quality: RankDAgger leads on completion, like, share, GRPO on long view, and follow.

\paragraph{Generalization}
To test whether what the student learns from the LLM teacher generalizes to unseen data, we compare it with a student distilled directly from the oracle ordering on a counterfactual dataset from a later period and a different experiment arm. The two students share the function class and the training recipe and differ only in their distillation target: the LLM teacher's ordering or the oracle ordering. The LLM student's gains hold under this distribution shift (Table~\ref{tab:shift}): it outperforms the oracle-order student on four of the five tasks and falls behind only on share.

\begin{table}[!htb]
\centering
\caption{Test under distribution shift: a later period and a counterfactual experiment arm. Both students use the same function class and are distilled from the oracle ordering or from the LLM teacher's ordering. Bold: the significantly better of the two students (paired bootstrap, 95\%). }
\label{tab:shift}
\small
\setlength{\tabcolsep}{4pt}
\begin{tabular}{@{}lccc@{}}
\toprule
Metric &  Oracle-order & LLM-order \\
\midrule
Completion & 0.7242 & \textbf{0.7298} \\
Long view  & 0.7740 & \textbf{0.7773} \\
Like & 0.7319 & \textbf{0.7367} \\
Follow & 0.6218 & \textbf{0.6361} \\
Share & \textbf{0.6570} & 0.6510 \\
\bottomrule
\end{tabular}
\vspace{-12pt}
\end{table}

\paragraph{Distillation}
\label{sec:exp-distill}

\begin{table}[!htb]
\centering
\caption{Distillation from LLM teacher-light on the general-traffic test set, averaged over all available labels. Recovery is the share of the teacher's NDCG@10 gain over the baseline that a student keeps, $(M_{\mathrm{student}}-M_{\mathrm{base}})/(M_{\mathrm{teacher}}-M_{\mathrm{base}})$.}
\label{tab:distill}
\small
\setlength{\tabcolsep}{3.5pt}
\begin{tabular}{@{}lcccc@{}}
\toprule
Model & NDCG@10 & Recovery & AUC & \shortstack{Interested\\NDCG@10} \\
\midrule
Baseline VM & 0.6218 & -- & 0.5606 & 0.8843 \\
LLM teacher-light & \textbf{0.6688} & -- & 0.5888 & -- \\
Student, no LLM & 0.6249 & 6.6\% & 0.6344 & 0.8726 \\
Student, LLM teacher & 0.6644 & \textbf{90.6\%} & \textbf{0.6791} & \textbf{0.8866} \\
\bottomrule
\end{tabular}
\end{table}

The LLM-distilled student recovers 90.6\% of the teacher's NDCG gain over the baseline (Table~\ref{tab:distill}), and its AUC exceeds the teacher's by 0.090, because its scores are comparable across requests whereas the teacher only ranks within a request. The ordering gain comes from the teacher, not the function class: the same student distilled from the baseline score instead of the LLM teacher recovers only 6.6\%.

\subsection{Online Results}
\label{sec:exp-online}

\begin{table}[t]
\centering
\caption{Online results: relative changes (\%) versus each control; each column is a separate experiment. Watch time is video watch time on short-video Surfaces A and B and feed watch time on Surface C. INI ratio: Interested actions divided by Not-Interested actions.}
\label{tab:online}
\small
\setlength{\tabcolsep}{3pt}
\begin{tabular*}{0.6\linewidth}{@{\extracolsep{\fill}}p{0.26\linewidth}rrr@{}}
\toprule
Metric & Surface A & Surface B & Surface C \\
\midrule
Sessions & $+0.04$ & $+0.06$ & $+0.019$ \\
Watch time & $+0.96$ & $+0.93$ & $+0.62$ \\
Sharing & $+1.42$ & $+3.17$ & -- \\
\midrule
INI ratio & $+23.16$ & $+2.63$ & -- \\
\midrule
High-priority cohort sessions & -- & -- & $+0.19$ \\
\bottomrule
\end{tabular*}
\end{table}

\paragraph{Metric summary}
\label{sec:online-metric-summary}
Table~\ref{tab:online} summarizes three separate experiments, each against its own control model. All three raise sessions and watch time, the latter by $0.62\%$ to $0.96\%$. The INI ratio improves on both Surface~A and Surface~B ($23.16\%$ and $2.63\%$ respectively). Several launches have been deployed online and serve live traffic.

\paragraph{Where the gain comes from}
\label{sec:online-gain-breakdown}
Table~\ref{tab:attribution} holds the integration and score weight fixed while varying the distillation target and guards. Students distilled from the baseline ordering raise watch time but leave the surface's session proxy unchanged and reduce private sharing. Switching the target to the LLM teacher raises the session proxy ($+0.10\%$), and adding sharing and Interested guards raises it further ($+0.33\%$) while turning sharing from flat to $+4.49\%$. An extra exit guard trades a little of these gains for more distinct impressions, so the guards select an operating point rather than merely blocking regressions. Finally, we replace the LLM student with other learned scores, including a model trained to optimize user interests, a model trained to optimize retention, and an EMER model. Each model was added at a weight matched to the student's (Table~\ref{tab:signal-comparison}). In a seven-day A/B test, all three variants produced fewer sessions than both the baseline model and the LLM student. This indicates that the gain does not come from simply adding a strong learned component: a score distilled from the LLM teacher provides better recommendation than scores trained on individual outcomes. It also shows that the baseline is already highly tuned and hard to beat: adding an additional learned score with high weight can easily hurt performance.

\begin{table}[t]
\centering
\caption{Attribution on Surface~B (\%), integration and score weight fixed. Session prox.: the surface's session proxy; Share: private sharing; $^\circ$: non-significant.}
\label{tab:attribution}
\small
\setlength{\tabcolsep}{2pt}
\begin{tabular*}{0.6\linewidth}{@{\extracolsep{\fill}}p{0.27\linewidth}rrr@{}}
\toprule
Student target and guards & \shortstack{Session\\prox.} & \shortstack{Watch\\time} & Share \\
\midrule
Baseline order & $+0.03\ns$ & $+0.46$ & $-3.24$ \\
Baseline order, more terms & $+0.03\ns$ & $+0.26$ & $-2.19$ \\
LLM, no guards & $+0.10$ & $+0.99$ & $-0.14\ns$ \\
LLM, share/Interested guards & $+0.33$ & $+0.59$ & $+4.49$ \\
LLM, plus exit guard & $+0.30$ & $+0.40$ & $+3.99$ \\
\bottomrule
\end{tabular*}
\end{table}

\begin{table}[t]
\centering
\caption{Other learned scores in place of the LLM student at matched scale, seven-day changes (\%).  The I-, R-, and E-scores come from three models: one that predicts interest match, one that predicts user retention, and an EMER model.}
\label{tab:signal-comparison}
\small
\setlength{\tabcolsep}{4pt}
\begin{tabular*}{174.4pt}{@{\extracolsep{\fill}}lcc@{}}
\toprule
Added score & Session \\
\midrule
LLM student & $+0.06$\\
I-score & $-0.08$ \\
R-score & $-0.05$ \\
E-score & $-0.07$ \\
\bottomrule
\end{tabular*}
\end{table}

\begin{figure}[t]
\centering
\includegraphics[width=0.6\linewidth]{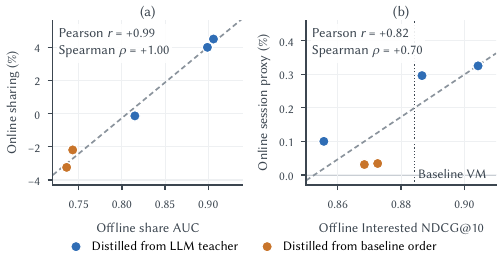}
\vspace{-14pt}
\caption{Offline metrics on the held-out set versus online changes for the five students of Table~\ref{tab:attribution}; each point is one student. (a) Share AUC, averaged over the share labels, versus online sharing. (b) Interested NDCG@10 versus online session proxy; the dotted line marks the baseline value model. Dashed: least-squares fit.}
\label{fig:ooc}
\vspace{-8pt}
\end{figure}

\paragraph{Offline--online consistency}
\label{sec:online-consistency}
To check that the offline screen of Section~\ref{sec:exp-setup} anticipates live outcomes, we pair the offline metrics of the five students in Table~\ref{tab:attribution} with their online changes (Figure~\ref{fig:ooc}). Share AUC orders the students' online sharing changes exactly as observed (Pearson $r=0.99$, Spearman $\rho=1.00$), so the offline labels reflect how users actually respond to the served lists. Offline ranking quality also carries over to sessions: Interested NDCG@10 rises with the session proxy (Pearson $r=0.82$, Spearman $\rho=0.70$), and the two guarded students exceed the baseline value model on this metric and also yield the largest session gains. Although five students are too few to calibrate effect sizes, these offline metrics suffice to screen candidates before online testing.

\section{Conclusion and Future Work}
\label{sec:future}

LLM2VM distills an LLM recommender into a monotone student value model that serves in microseconds on CPU, under constraints that protect guardrail metrics. The student recovers over 90\% of its teacher's ordering gain, outperforms a heavily tuned baseline offline, and lifts sessions online; ablations show that the LLM teacher and the guards together produce gains that neither distilling the baseline ordering nor adding other learned scores reproduces. Future work will explore domain-specific LLM teachers, distill the teacher's reasoning, not only its ordering, into the student, and train students for every stage of the cascade from a single teacher.

\bibliographystyle{assets/plainnat}
\bibliography{refs}

\clearpage
\beginappendix
\raggedbottom

\section{Teacher Prompt}
\label{app:prompt}

Figure~\ref{fig:teacher-prompt} shows an abridged prompt. Each feature row lists the candidate indices sorted by that feature, best first, as \texttt{index(value)}, so each row gives the model the feature's complete ranking of the slate together with the margins between neighbors. The features are the calibrated head predictions plus item context such as video length; the keys \texttt{p\_see\_more} and \texttt{p\_see\_less} denote predicted Interested and Not-Interested feedback. A final unsorted topic line groups indices by a coarse content-topic id. The user interaction history lists the viewer's recent watched and engaged videos by caption, and the candidate block gives each candidate's caption, so the model can judge what each video is about and how well it fits the viewer. The system instruction states the objective priority, marks the anti-signals, and fixes the output format: an optional rationale followed by exactly one \texttt{\#ranking} line with a complete best-first permutation. An output whose \texttt{\#ranking} line is missing, omits or repeats a candidate, or names an index outside the slate is invalid; it receives the format penalty of Eq.~\eqref{eq:grpo-reward} under GRPO and counts against the valid-output rate of Section~\ref{sec:exp-teacher}.

\begin{figure}[!htb]
\centering
\footnotesize
\begin{tcolorbox}[colback=gray!5,colframe=gray!50,boxrule=0.4pt,
                  left=4pt,right=4pt,top=3pt,bottom=3pt]
\begin{verbatim}
[SYSTEM]
Rank ALL candidates for this request, best first. 
Priority: 
... 
skip, see_less, hide, ... are anti-signals: push those candidates down. 
Business rules: Avoid repeating a topic, ...

Reason briefly, then end with ONE final line:
#ranking <every index once, best first>

[USER HISTORY with description]   # most recent first
watched: "street food tour, Bangkok" (100%),
         "knife sharpening basics" (92%), ...
engaged: share "30-min ramen at home",
         like "cast-iron care tips", ...
...

[CANDIDATES]   # index: caption
 3: "one-pan garlic noodles in 10 min"
 8: "night market dumplings, Taipei"
12: "what wok hei really is, by a chef"
27: "5 knife cuts every home cook needs"
44: "try not to laugh challenge #37"
...

[FEATURES]   # one row per signal, pre-sorted
p_complete: 12(0.71) 3(0.66) 27(0.61) 8(0.55)
topics    : 4821: 3 12 27 | 9134: 5 8 | ...
....

[ASSISTANT]
12 (wok hei) and 3 (garlic noodles) agree on
completion, like and see_more, and match the
viewer's cooking history, so they lead. 27
(knife cuts) tops share and fits the knife
video they watched, but would be a third
cooking video in a row; 8 (Taipei dumplings)
echo the street-food watch and go first. 44
is off-interest and tops skip: last...

#ranking 12 3 8 27 5 19 41 2 16 9 22 31 ... 44
\end{verbatim}
\end{tcolorbox}
\caption{Abridged teacher prompt. The completion is a brief free-text rationale followed by one \texttt{\#ranking} line, the only part that is parsed. }
\Description{An abridged teacher prompt: the user's interaction history, the candidate slate listed one feature per row with each candidate's value, and a completion made of a short rationale followed by a single ranking line of candidate indices.}
\label{fig:teacher-prompt}
\end{figure}

\section{Teacher Training Details}
\label{app:teacher}

\paragraph{Why label every position}
The usual application of DAgger to sequences~\citep{ross2011dagger,chang2015lols} cuts each rollout once. The learner generates the first $m-1$ positions (the \emph{roll-in}), which are frozen as context; the oracle's continuation from that prefix, $\pi^*(q\mid\hat\pi_{<m})$, is then supervised with teacher forcing, with $m$ drawn at random. RankDAgger instead labels every position of the learner's rollout with $a^*(q\mid\hat\pi_{<r})$, for three reasons. (i)~One decode yields $n_q$ supervised states rather than one cut. (ii)~There is no roll-in distribution to tune, leaving only learning rate and steps. (iii)~Every training state is the model's own: after the cut, a single-cut example conditions on oracle tokens again, so the covariate shift returns beyond depth $m$. In an ablation from the same SFT checkpoint, only the dense construction improved over SFT on watch completion and long view; single-cut with a uniform roll-in fell below SFT and lost head-of-list diversity, and an exposure-weighted single-cut variant gained private share but lost watch quality.

\paragraph{Agentic oracle tuning}
\label{par:oracle-tuning}
The oracle has many free parameters, from the band offsets $\beta$ to the quota pairs $(d,k)$ (Appendix~\ref{app:teacher}). They cannot be tuned on the oracle ordering alone, because RankDAgger shifts the policy systematically away from its SFT initialization, so an oracle that looks best in isolation can produce a worse final model. Hand tuning requires one engineer-driven SFT-plus-RankDAgger run per idea. We instead tune the oracle in a closed loop with an LLM coding agent driving the full pipeline (Figure~\ref{fig:agent}). In each round, the agent writes a batch of oracle variants as versioned modules, trains them in parallel, and checks each against a multi-objective acceptance specification on held-out slices. A table of SFT$\to$RankDAgger deltas lets it predict from the SFT checkpoint alone whether a variant will pass, so RankDAgger runs only for promising variants; this screening and the parallel rounds mean the search needs far fewer training runs than tuning one variant at a time. The agent's configuration and findings follow.

\paragraph{Agent configuration}
The tuned parameters are the band offsets $\beta$ of selected user feedback, the diversity tolerance $\lambda$, the quota pairs $(d,k)$, and the tie-break weight.
\begin{itemize}
\item \emph{Inputs.} The agent receives the acceptance specification, the per-cohort noise floors, the code of the current oracle, and the history of every variant tried so far with its evaluation results.
\item \emph{Actions.} Each round it proposes a batch of oracle variants, each written as a new versioned module, launches training (SFT, then RankDAgger) and reads back the evaluation on every held-out cohort.
\item \emph{Acceptance.} A variant passes if it improves key metrics over a reference model, matches it on the share and proactive feedback cohorts, and keeps topic-quota violations below a threshold, each judged against a per-cohort noise floor.
\item \emph{Screening.} A per-variant table of SFT$\to$RankDAgger deltas lets the agent predict from the SFT checkpoint alone whether a variant will still pass after RankDAgger, so RankDAgger runs only for variants projected to pass. This, together with running a batch of variants in parallel, means each round needs far fewer training runs than tuning one variant at a time by hand.
\item \emph{Isolation.} A variant uses one oracle implementation in both stages, and parallel variants are isolated through versioned modules, per-variant launch snapshots and pinned evaluation packages, so results stay attributable to a single change.
\end{itemize}

\paragraph{What the oracle search found}
Two findings changed the oracle itself. First, the topic quota alone suffices for diversity: with $\lambda=0$ in Eq.~\eqref{eq:oracle-step}, served-slate quota violations fall to $\leq 0.06\%$, while any $\lambda>0$ lowers watch completion at an equal long-watch threshold. Second, Not-Interested NDCG must be over-provisioned at SFT to survive RankDAgger's systematic loss. A six-round search produced five checkpoints that met every acceptance criterion; their gain on watch completion over the reference was within the noise floor, while every other margin was clear. Online results then redirected the search: the tuned model over-promoted long videos, so a second search traded long view for completion within a fixed long-view budget, mainly through the completion multiplier.

\section{Student Training Details}
\label{app:student-gam}

\paragraph{Model}
The student in our experiments is a monotone generalized additive model~\citep{hastie1990gam} over a set $\mathcal{H}\subseteq\mathcal{T}$ of prediction heads, with no intercept, since serving only compares scores:
\begin{equation}
s_\theta(\mathbf{x}_i) = \sum\nolimits_{t\in\mathcal{H}} f_t(x_{i,t}).
\label{eq:gam}
\end{equation}
Each shape function $f_t$ is piecewise linear over knots $\kappa_{t,1}<\dots<\kappa_{t,K}$ with values $y_{t,1:K}$, and flat outside them. With $m_t\in\{+1,-1\}$ the prior direction of head $t$,
\begin{equation}
y_{t,k} = \sum\nolimits_{k'<k} \delta_{t,k'},\qquad \delta_{t,k} = m_t\,\mathrm{softplus}(\theta_{t,k}).
\label{eq:monotone}
\end{equation}
This parameterization delivers the three properties of Section~\ref{sec:student}:
\begin{itemize}
\item \emph{Monotone for any $\theta$:} $\mathrm{softplus}>0$, so gradient descent needs no projection, penalty or feasibility check, and no parameter setting, during or after training, breaks the guarantee.
\item \emph{Light to serve:} with $|\mathcal{H}|$ heads and $K$ knots the student has $|\mathcal{H}|(K-1)$ free values, and inference is one binary search and one interpolation per head.
\item \emph{Interpretable:} each head contributes through a single curve $f_t$ that can be plotted and reviewed on its own.
\end{itemize}
The model is also identifiable: shifting one curve up by $c$ and another down by $c$ would leave $s_\theta$ unchanged; $y_{t,1}=0$ anchors every curve at its first knot and removes this freedom.

\begin{figure}[t]
\centering
\begin{tikzpicture}
\begin{axis}[
  width=0.6\linewidth, height=34mm,
  xlabel={knot index (predicted score quantiles)},
  ylabel={$f_t$ contribution},
  xlabel style={font=\scriptsize}, ylabel style={font=\scriptsize},
  tick label style={font=\scriptsize},
  ymin=0, ymax=9.8, xmin=1, xmax=16,
  grid=both, grid style={black!12},
  every axis plot/.append style={very thick}
]
\addplot[mark=*, mark size=1.1pt, black] coordinates {
(1,0) (2,1.88) (3,2.38) (4,2.66) (5,2.95) (6,3.16) (7,3.38) (8,3.63)
(9,3.81) (10,3.97) (11,4.20) (12,4.42) (13,4.76) (14,4.93) (15,5.67) (16,9.01)
};
\end{axis}
\end{tikzpicture}
\caption{A learned shape function: the curve for a raw prediction score. Knots sit at quantiles of the head, so their abscissae are extremely non-uniform.}
\Description{A line chart of sixteen knot values rising monotonically from 0 to 9.01, with a large jump at the first step and another at the final step, and a gentle rise in between.}
\label{fig:curve}
\end{figure}
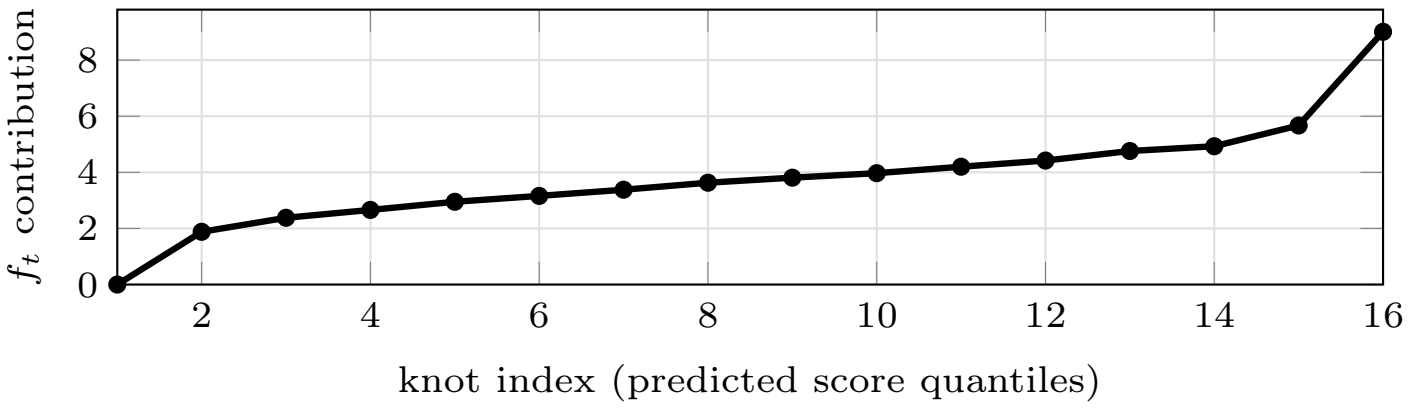

\paragraph{Knots}
The selected student uses 14 heads with 16 knots each, i.e., 224 knot values of which 210 are free; an 18-head variant has 270. Figure~\ref{fig:curve} shows one learned curve. The first knot abscissa $\kappa_{t,1}$ is pinned at $x=0$, and we re-anchor through the origin on export. The other knots sit at empirical quantiles of each head because head distributions are extremely heavy-tailed (median raw prediction score is $\sim\!6\times10^{-4}$ while the range extends to $\sim\!1$). 

\paragraph{Pointwise loss}
With $\sigma(s_i/T)$ mapping the student score $s_i=s_\theta(\mathbf{x}_i)$ to $(0,1)$, the pointwise term of Eq.~\eqref{eq:fit} is soft-label binary cross-entropy against the teacher target,
\begin{equation}
\mathcal{L}_{\mathrm{point}} = -\frac{1}{N}\sum\nolimits_i \big[\tilde\rho_i \log\sigma(s_i/T) + (1-\tilde\rho_i)\log\big(1-\sigma(s_i/T)\big)\big].
\label{eq:point}
\end{equation}
For a soft label $\tilde\rho_i\in[0,1]$ it decomposes as $H(\tilde\rho_i)+\mathrm{KL}\big(\tilde\rho_i\,\|\,\sigma(s_i/T)\big)$, so it minimizes a KL divergence to the teacher's target rather than maximizing a Bernoulli likelihood at a hard label. Its gradient $\frac{1}{T}\big(\sigma(s_i/T)-\tilde\rho_i\big)$ is bounded in $[-1/T,1/T]$, whereas squared error on the logit lets a few extreme scores dominate.

\paragraph{Listwise loss}
$\mathcal{L}_{\mathrm{list}}$ is computed within each request, and we support four choices. RankNet uses the teacher's margin as a soft target over pairs, $\mathrm{BCE}\big(s_i-s_j,\ \sigma((\tilde\rho_i-\tilde\rho_j)/T_{\mathrm{p}})\big)$~\citep{burges2005ranknet}. Hinge applies $\mathrm{relu}\big(\gamma-(s_i-s_j)\big)$ over pairs with $\tilde\rho_i>\tilde\rho_j$, with margin $\gamma$. LambdaRank weights the pairwise logistic loss by $|\Delta\mathrm{NDCG}_{ij}|$, the change in the request's NDCG when $i$ and $j$ swap places, recomputed at each step from the student's current order~\citep{burges2010lambdamart}. ListNet is the listwise softmax cross-entropy between the student's and the teacher's score distributions over the request~\citep{cao2007listnet}. NDCG divides the DCG of an ordering by the ideal DCG (IDCG) of the best possible ordering~\citep{jarvelin2002ndcg}, so a request whose gains are all zero has $\mathrm{IDCG}=0$ and an undefined $\Delta\mathrm{NDCG}$. We floor IDCG at $1$ rather than at a small $\epsilon$: an $\epsilon$ floor inflates the LambdaRank weight to $O(10^8)$, whereas a floor of $1$ makes these uninformative pairs contribute $\approx 0$.

\paragraph{Smoothness regularizer}
The regularizer $\mathcal{R}$ of Eq.~\eqref{eq:fit} penalizes the second differences of the curves over interior knots,
\begin{equation}
\mathcal{R}(\theta) = \operatorname*{mean}_{t,\;k=2,\dots,K-1}\big(y_{t,k+1} - 2y_{t,k} + y_{t,k-1}\big)^2,
\label{eq:smooth}
\end{equation}
with $\lambda_{\mathrm{reg}}=10^{-2}$.

\section{Integration Methods}
\label{app:integration}
These are alternative deployment choices to be matched to different use cases.

\textbf{Method 1: retune the incumbent formula.} Restrict the student's curves to the analytic formula family already supported by the incumbent value model, and use teacher distillation to fit that formula's weights and shape parameters. This preserves existing serving machinery, review practices and tuning levers, but its ceiling is the expressiveness of the incumbent formula, and changing shared terms requires coordination with the teams that own them.

\textbf{Method 2: add the student as a component.} The incumbent score is kept and a bounded term $w\,\mathrm{Rep}(s_\theta)$ is added at the final ranking pass, where $\mathrm{Rep}$ is a bounded monotone reparameterization. The weight $w$ can be scanned from a small overlay to a dominant student; dominance must be measured through an NDCG-based component ablation on common requests, not inferred from coefficients or raw score magnitudes. Changes to the incumbent value model alter the student's effective influence, which makes tuning either part in isolation less efficient.

\textbf{Method 3: replace the incumbent value model.} One learned score avoids overlapping terms and gives later teacher and student improvements a cleaner feedback loop. The adoption bar is higher: the student must independently preserve calibration, protected outcomes and the product constraints carried by the incumbent, and existing tuning workflows and ownership boundaries would need to be rebuilt; a gain from Method~2 does not by itself justify full replacement.

\textbf{Method 4: supply a list to the reranker.} Sort candidates by the student and add the ordering as a list generator for the list reranker, which can compare it with other lists and apply slate-level constraints such as diversity. The effect is limited by the candidates reaching the reranker and by whether its arbitration selects the student's list, and it adds list-generation compute.

\end{document}